\documentclass[12pt]{article}
\usepackage[left=2.5cm,top=2.50cm,right=2.5cm,bottom=2.50cm]{geometry}
\usepackage[utf8]{inputenc}          
\usepackage[english]{babel}
\usepackage{mathrsfs}
\usepackage{amsmath,amssymb,latexsym,color,cancel,graphicx,bbm,colortbl}
\usepackage{ragged2e}
\usepackage{cite}
\usepackage{graphicx}
\usepackage{float}
\usepackage{caption}
\usepackage{subcaption}
\graphicspath{{Figures/}}
\begin{document}
\date{}

\title{$ABC$-Trilayer Graphene in magnetic fields}
\author{Enrique Choreño O and David J Fernández C\footnote{{\it E-mail address:} enrique.choreno@cinvestav.mx}} 
\maketitle
\begin{minipage}{0.9\textwidth}
\begin{center}
Physics Department, Cinvestav
P.O.B. 14-740, 07000 México City, México
\end{center}

\end{minipage}

\begin{abstract}
In this paper, we study the quantum behavior of electrons in $ABC$-stacked trilayer graphene placed in orthogonal magnetic fields using third-order supersymmetric quantum mechanics. The problem is reduced to two one dimensional stationary Schrödinger equations which are intertwined by third-order differential operators. Analytical solutions for the bound-state energies are derived for some magnetic fields leading to auxiliary shape-invariant Schrödinger potentials. The energy spectrum for each class of magnetic fields is analyzed, and the corresponding probability and current densities for the ground and first excited states are calculated.
\end{abstract}
\section{Introduction}
The study of electrons in two-dimensional materials, such as single-layer graphene, has uncovered new perspectives in condensed matter physics. In particular, the interaction of these electrons with magnetic fields perpendicular to the graphene surface has been the subject of intense research for both single-layer and bilayer graphene, due to their unique electronic properties and potential applications in nanoelectronic devices \cite{Nov1,Cas}. In fact, in recent years it has been shown that in single-layer graphene the low-energy electrons behave as massless Dirac fermions, leading to the analysis of interesting phenomena such as the anomalous quantum Hall effect and the Klein paradox \cite{Gus,Kat}. Subsequently, bilayer graphene became of great interest after discovering that its low-energy effective Hamiltonian describes chiral quasiparticles with parabolic dispersion relation and 2$\pi$ Berry phase, as confirmed by quantum Hall experiments and ARPES measurements \cite{EMC,Nov2,Ohta}. Thus, one could suspect that supersymmetric quantum mechanics (SUSY-QM) could be used to obtain analytic solutions for the $ABC$-stacked multilayer graphene, since at low energies the corresponding effective Hamiltonian reduces to a $\vec{k}\cdot \vec{p}$ type interaction where the operator $p=p_{x}-ip_{y}$ is raised to a power $n$ that coincides with the number of layers of the system. This fact suggests trying to connect with the $n$th order SUSY-QM, since the first and second-order SUSY-QM have been used successfully to find explicit expressions for the bound states of charge carriers in single-layer and bilayer graphene placed in perpendicular magnetic fields. In both cases the two auxiliary susy partner potentials became shape invariant, by appropriately choosing the factorization energies involved \cite{Kuru,Fer2,FeGa}. Moreover, unlike singlelayer graphene the bilayer graphene energy spectrum exhibits a doubly degenerate ground state, as well as an explicit dependence of the wave vector $k$, except in the case of a constant homogeneous magnetic field.

Our aim in this work is to implement the third-order SUSY- QM for studying $ABC$-trilayer graphene in external magnetic fields, such that the two auxiliary Schrödinger potentials involved that are become shape-invariant. To do that, we have organized this article as follows. In Section 2, a brief introduction to $ABC$-stacked trilayer graphene is presented, as well as the corresponding effective Hamiltonian in external magnetic fields and the SUSY quantum mechanical method which will be used to address the problem. In Section 3, several magnetic fields profiles that can be solved exactly using the susy method are shown. Finally, our conclusions will be presented at section 4. 

\section{ABC-stacked trilayer graphene:
tight-binding model}
\begin{figure}[ht]
\centering
\includegraphics[scale=.8]{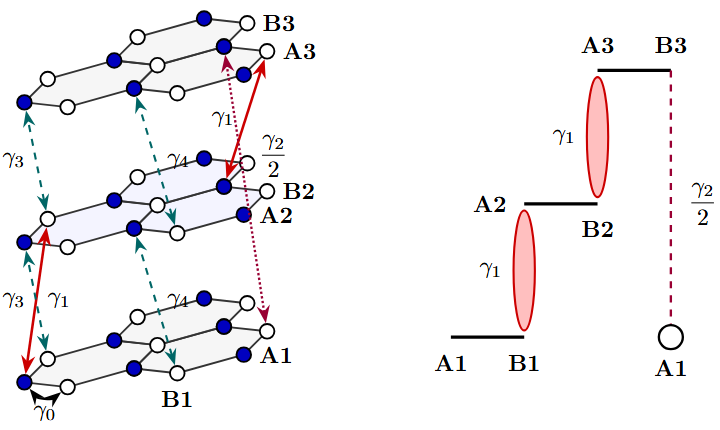}
\caption{ Atomic structure of trilayer graphene with (rhombohedral) $ABC$ stacking.}
\label{f1}
\end{figure}

Trilayer graphene is a material composed by three layers of carbon atoms, each one with a honeycomb crystal structure. In particular, the so-called $ABC$-stacked trilayer graphene is arranged as in  Figure~\ref{f1}, with the carbon atoms in each layer being non equivalent as each layer is offset relative to the others. This configuration begins with the bottom single-layer graphene, represented as a hexagonal lattice of carbon atoms $A_1$ and $B_1$. The second (middle) graphene layer is placed on top of the first one, shifted horizontally so that the carbon atoms $B_2$ of the second layer are directly above the centers of the hexagons of the first layer, while the $A_2$ atoms of the second layer are exactly above the $B_1$ atoms of the first layer. Finally, the third graphene layer is placed on top of the second one by applying the same horizontal shifting that was used to place the second layer on top of the first. As a result, the $A_{3}$ atoms of the third layer are exactly on top of the $B_{2}$ atoms of the second layer, and the $B_3$ atoms of the third layer are exactly on top of the $A_1$ atoms of the first layer, completing a cyclic $ABC$ stacking pattern \cite{Latin,Guinea,Manes,Lu,Koshino1,Fan}.

\newpage
The parameter $\gamma_{0}$ describes the nearest neighbor coupling within each layer, the parameters $\gamma_{1}$, $\gamma_{3}$, $\gamma_{4}$ characterize the interlayers coupling, and $\gamma_{2}$ describes the next-nearest layer coupling. In a representation of the sublattice sites in the order $A_1$, $B_1$, $A_2$, $B_2$, $A_3$, $B_3$, the trilayer Hamiltonian near
valley K can be expressed in the form \cite{Koshino2,Seo}:
\begin{equation}
\mathcal{H}_{ABC}=\left(\begin{matrix}
U_{1} & \nu_{0}\pi & \nu_{4}\pi & \nu_{3}\pi^{\dag} &0 & \gamma_{2}/2 \\
\nu_{0}\pi^{\dag} & U_{1} & \gamma_{1} & \nu_{4}\pi& 0 & 0 \\
\nu_{4}\pi^{\dag}& \gamma_{1}& U_{2} & \nu_{0}\pi & \nu_{4}\pi & \nu_{3}\pi^{\dag} \\ 
\nu_{3}\pi& \nu_{4}\pi^{\dag} & \nu_{0}\pi^{\dag} & U_{2} & \gamma_{1} & \nu_{4}\pi\\
0 & 0 & \nu_{4}\pi^{\dag}& \gamma_{1} & U_{3} & \nu_{0}\pi \\
\gamma_{2}/2 & 0 & \nu_{3}\pi & \nu_{4}\pi^{\dag} & \nu_{0}\pi^{\dag} & U_{3}
\end{matrix}\right),
\end{equation}
where $U_{1},$ $U_{2}$ and $U_{3}$ characterize the interlayers asymmetry, $\pi=p_{x}-ip_{y}$ and $\nu_{j}=\frac{\sqrt{3}}{2} a\gamma_{j}/\hbar$. By reordering the sites as $A_1$, $B_3$, $B_1$, $A_2$, $B_2$, $A_3$ with $\gamma_{2}=\gamma_{3}=\gamma_{4}=U_{1}=U_{2}=U_{3}=0$, the above Hamiltonian can be rewritten in the way 
\begin{equation}
\mathcal{H}_{ABC}=\left(\begin{matrix}
0&0&0&0&0&\nu_{0}\pi\\
0&0&0&0&\nu_{0}\pi^{\dag}& 0 \\
0&0&0&\nu_{0}\pi& 0&\gamma_{1}\\ 
0&0&\nu_{0}\pi^{\dag}&0&       \gamma_{1}&0\\
0&\nu_{0}\pi&0&\gamma_{1}&0&0\\
\nu_{0}\pi^{\dag}&0&       \gamma_{1}&0&0&0
\end{matrix}\right).
\end{equation}
The corresponding eigenvalues are given by \cite{Koshino2} 
\begin{equation}
E=\pm\sqrt{\nu_{0}|p|^{2}+\gamma^{2}_{1}+2\nu_{0}\gamma_{1}|p|\cos(\varphi)},
\end{equation}
with $\varphi$ being a solution of the equation 
\begin{equation}
\nu_{0}|p|\sin(4\varphi)+\gamma_{1}\sin(3\varphi)=0.
\end{equation}
From the eigenvalue equation $\mathcal{H}_{ABC}\mathbf{\Psi}=E\mathbf{\Psi}$ for $E\ll\gamma_{1}$, the effective Hamiltonian of the $ABC$-stacked trilayer graphene arises:
\begin{equation}
\mathcal{H}^{eff}_{ABC}=\frac{\nu^{3}_{0}}{\gamma^{2}_{1}}\left(\begin{matrix}
0&(\pi)^{3}\\
(\pi^{\dag})^{3}&0
\end{matrix}\right),\label{Heff}
\end{equation}
whose eigenvalues are
\begin{equation}
\epsilon_{ABC}\approx\pm\frac{\nu^{3}_{0}|p|^{3}}{\gamma^{2}_{1}}.
\end{equation}
If a magnetic field is applied, in the effective Hamiltonian the minimal coupling rule transforms $\vec{p}$ into $\vec{P}=\vec{p}+\frac{e}{c}\vec{A}$. In this work, a generic magnetic field which is orthogonal to the trilayer surface ($x-y$ plane) and changes only along a fixed direction $(x)$ is considered. In the Landau gauge the vector potential can be chosen as $\vec{A} = (0,\mathcal{A}(x),0)$, which implies that $\vec{B}= (0,0,\mathcal{B}(x))$, $\mathcal{B}(x)=\mathcal{A}'(x)$. Therefore, the eigenvalue equation associated to the effective Hamiltonian (\ref{Heff}) reads
\begin{equation}
H\Psi(x,y)=\frac{\nu^{3}_{0}}{\gamma^{2}_{1}}\left(\begin{matrix}
0&(\Pi)^{3}\\
(\Pi^{\dag})^{3}&0
\end{matrix}\right)\Psi(x,y)=E\Psi(x,y),\label{Hf=Ef}
\end{equation}
where $\Pi=p_{x}-ip_{y}-i\frac{e}{c}\mathcal{A}(x)$. Since this equation is invariant under translations along $y$-direction, the eigenstates of the effective Hamiltonian can be written as 
\begin{equation}
\Psi(x,y)=e^{iky}\left(\begin{matrix}
i\psi^{(3)}(x)\\
\psi^{(0)}(x)
\end{matrix}\right),\label{Psi}
\end{equation}
with $k$ being the wave-number in $y$-direction. By substituting (\ref{Psi}) into the eigenvalue equation (\ref{Hf=Ef}) the following system of equations is obtained:
\begin{align}
\begin{aligned}
(L^{-}_{1})^{3}\psi^{(0)}(x)&=\mathcal{E}\psi^{(3)}(x),\\
(L^{+}_{1})^{3}\psi^{(3)}(x)&=\mathcal{E}\psi^{(0)}(x),\label{System1}
\end{aligned}
\end{align}
where 
\begin{equation}
L^{-}_{1}=\frac{d}{dx}+k+\frac{e}{c\hbar}\mathcal{A}(x),\quad\quad\mathcal{E}=\frac{E\gamma^{2}_{1}}{\hbar^{3}\nu^{3}_{0}}.
\end{equation}
Let us note that if the external magnetic field is homogeneous, $\vec{B}=B_{0}\hat{k}$, it turns out that $\mathcal{A}(x)=B_{0}x$ and thus $L^{-}_{1}=\frac{d}{dx}+k+\frac{eB_{0}}{c\hbar}x$. Later on we will show that this choice leads to two intertwined harmonic oscillator Hamiltonians, supplying us with the simplest exactly solvable problem for trilayer graphene. However, it seems hard to identity another class of magnetic fields producing an exactly solvable model for which the third-order intertwining operators of Eq.(\ref{System1}) are the third power of a first-order differential operator. Hence, from now on we will include some extra terms in our model leading to plenty of exactly solvable problems. We will take this into account by asking that the intertwining operators of Eq.(\ref{System1}) are the product of three (in principle) different factorization operators, which is fulfilled if we ask simply that 
\begin{align}
\begin{aligned}
\mathcal{L}^{-}_{3}\psi^{(0)}(x)&=\mathcal{E}\psi^{(3)}(x),\\\mathcal{L}^{+}_{3}\psi^{(3)}(x)&=\mathcal{E}\psi^{(0)}(x),\label{System}
\end{aligned}
\end{align} 
where $\mathcal{L}^{\pm}_{3}$ are the third-order differential operators 
\begin{align}
\begin{aligned}
\mathcal{L}^{-}_{3}&=\frac{d^{3}}{dx^{3}}+\alpha(x) \frac{d^{2}}{dx^{2}}+\beta(x)\frac{d}{dx}+\gamma(x),\\ 
\mathcal{L}^{+}_{3}&=-\frac{d^{3}}{dx^{3}}+\alpha(x) \frac{d^{2}}{dx^{2}}+\left(2\alpha'(x)-\beta(x)\right)\frac{d}{dx}+\gamma(x)-\beta'(x)+\alpha''(x),\label{L-,L+}
\end{aligned}
\end{align}
with $\alpha(x)$ being given by 
\begin{equation}
\alpha(x)=3\left(k+\frac{e}{c\hbar}\mathcal{A}(x)\right).\label{Alfa-E}
\end{equation} 
Additionally, two key assumptions are made: $(i)$ $\alpha(x)$ and $\mathcal{A}(x)$ are always related by equation (\ref{Alfa-E}); $(ii)$ the relationships between $\beta(x)$, $\gamma(x)$ and $\alpha(x)$ must ensure that $\mathcal{L}^{-}_{3}$ intertwines two Hermitian Schrödinger Hamiltonians \cite{Fer1,F2,F3} (see Eqs.(\ref{gama}-\ref{Alfa1}) below).  From a physical viewpoint, these assumptions imply that, similarly to the case of bilayer graphene in external magnetic fields, additional terms in the effective Hamiltonian of equation (\ref{Hf=Ef}) have to be included, which could represent long-range hopping processes, spatially dependent external potentials, and other analogous effects \cite{Fer2}.

By decoupling now equations (\ref{System}), it is found that $\psi^{(0)}_{n}$ and $\psi^{(3)}_{n}$ must fulfill
\begin{equation}
\mathcal{L}^{+}_{3}\mathcal{L}^{-}_{3}\psi^{(0)}_{n}=\mathcal{E}^{2}\psi^{(0)}_{n},\quad\quad\mathcal{L}^{-}_{3}\mathcal{L}^{+}_{3}\psi^{(3)}_{n}=\mathcal{E}^{2}\psi^{(3)}_{n}.
\end{equation}
Moreover, since equation (\ref{Alfa-E}) defines the relationship between the function $\alpha(x)$ and the vector potential amplitude $\mathcal{A}(x)$, the magnetic field becomes \cite{Midya,Castillo}:
\begin{equation}
\mathcal{B}(x)=\frac{c\hbar}{3e}\alpha'(x).\label{MAg}
\end{equation}
\subsection{Third-order SUSY QM}
Let $H_{0}$ and $H_{3}$ be two Schrödinger Hamiltonians
\begin{equation}
H_{0}=-\frac{d^{2}}{dx^{2}}+V_{0}(x)\quad\quad H_{3}=-\frac{d^{2}}{dx^{2}}+V_{3}(x),
\end{equation}
and let $\psi^{(0)}_{n}$, $\psi^{(3)}_{n}$ be the corresponding eigenfunction, i.e., $H_{0}\psi^{(0)}_{n}=\mathcal{E}^{(0)}_{n}\psi^{(0)}_{n}$ and $H_{3}\psi^{(3)}_{n}=\mathcal{E}^{(3)}_{n}\psi^{(3)}_{n}$. The Hamiltonians $H_{0}$ and $H_{3}$ are intertwined by the operators $\mathcal{L}^{-}_{3}$ and $\mathcal{L}^{+}_{3}$ as follows \cite{Fer1},
\begin{equation}
H_{3}\mathcal{L}^{-}_{3}=\mathcal{L}^{-}_{3}H_{0},\quad\quad
H_{0}\mathcal{L}^{+}_{3}=\mathcal{L}^{+}_{3}H_{3},\label{H0L=LH3}
\end{equation}   
where the operator $\mathcal{L}^{\pm}_{3}$ are given by Eq.(\ref{L-,L+}). The consequences of fulfilling Eq.(\ref{H0L=LH3}) are that 
\begin{equation}
V_{3}(x)=V_{0}(x)+2\alpha'\label{V3},
\end{equation} 
\begin{align}
\gamma(x) &=\frac{(\epsilon_0+\epsilon_1+\epsilon_2) \left(V_0+\alpha'+\alpha^{2}\right)}{4\alpha}-\frac{3V_0\alpha'}{4 \alpha}+\frac{V_0''}{8 \alpha}-\frac{3V_0 \alpha}{4}-\frac{3 V_0^2}{8 \alpha}-\frac{3V_0'}{4}+\frac{\alpha'''}{8\alpha}\nonumber\\&-\frac{\alpha\alpha'}{4}-\frac{5(\alpha')^{2}}{8 \alpha}+\frac{\left(\epsilon_0-\epsilon_1-\epsilon_2\right)^{2}-4\epsilon_{1}\epsilon_{2}}{8\alpha}+\frac{\alpha^{3
}}{8},\label{gama}
\end{align}
\begin{equation}
\beta(x)=\frac{\alpha^{2}}{2}-\frac{\alpha'}{2}-\frac{3}{2}V_{0}+\frac{\epsilon_{0}+\epsilon_{1}+\epsilon_{2}}{2}\label{beta},
\end{equation}
where  $\alpha:=\alpha(x)$ is given by 
\begin{equation}
\alpha(x)=-\frac{W'(u_0(x),u_1(x),u_2(x))}{W(u_0(x),u_1(x),u_2(x))}\label{Alfa1}.
\end{equation}
Note that $u_0(x)$, $u_{1}(x)$, $u_{2}(x)$ are three formal eigenfunctions of $H_{0}$, called seed solutions, while $\epsilon_{0}$, $\epsilon_{1}$ and $\epsilon_{2}$ are their corresponding formal eigenvalues, referred to as factorization energies. Additionally, $W(u_0,u_1,u_2)$ denotes the Wronskian of these three seed solutions.

In this work, the three factorization energies will be chosen to be real, such that the two auxiliary potentials $V_{0}(x)$ and $V_{3}(x)$ become shape-invariant \cite{Cari,Jun}. Consequently, the seed solutions are chosen as $u_{0}(x)=\psi^{(0)}_{0}(x)$, $u_{1}(x)=\psi^{(0)}_{1}(x)$, and $u_{2}=\psi^{(0)}_{2}$, while the corresponding factorization energies are $\epsilon_{0}=\mathcal{E}^{(0)}_{0}$, $\epsilon_{1}=\mathcal{E}^{(0)}_{1}$ and $\epsilon_{2}=\mathcal{E}^{(0)}_{2}$. This choice guarantees that the key function $\alpha(x)$ is free of singularities. Moreover, the spectrum of $H_{3}$ is identical to that of $H_{0}$, except by the first three lowest energy levels. 

The eigenfunctions $\psi^{(0)}_{n}$ and $\psi^{(3)}_{n}$ of the Hamiltonians $H_{0}$ and $H_{3}$ are related by the operator $\mathcal{L}^{-}_{3}$ as follows:
\begin{equation}
\psi_n^{(3)} = \frac{\mathcal{L}_3^- \psi_{n+3}^{(0)}}{\sqrt{(\mathcal{E}_{n+3}^{(0)} -\mathcal{E}^{(0)}_{0})(\mathcal{E}_{n+3}^{(0)} - \mathcal{E}^{(0)}_{1}) (\mathcal{E}_{n+3}^{(0)} - \mathcal{E}^{(0)}_{2})}},\quad\quad \mathcal{E}^{(3)}_{n}=\mathcal{E}^{(0)}_{n+3}\quad n=0,1,2,...\label{psi-n3}. 
\end{equation}
Besides, the two products of the intertwining operators $\mathcal{L}^{-}_{3}$ and $\mathcal{L}^{+}_{3}=(\mathcal{L}^{-}_{3})^{\dag}$ become third degree polynomials in the Hamiltonians $H_{0}$ and $H_{3}$, leading to the following expressions:
\begin{align}
\mathcal{L}_3^{+}\mathcal{L}_3^{-}\psi^{(0)}_{n}&=(H_{0}-\epsilon_0)(H_{0}-\epsilon_1)(H_{0}-\epsilon_2)\psi^{(0)}_{n}\nonumber \\&=(\mathcal{E}^{(0)}_{n}-\mathcal{E}^{(0)}_{0})(\mathcal{E}^{(0)}_{n}-\mathcal{E}^{(0)}_{1})(\mathcal{E}^{(0)}_{n}-\mathcal{E}^{(0)}_{2})\psi^{(0)}_{n},\label{L3+L3-c}
\end{align}
\begin{align}
\mathcal{L}_3^{-}\mathcal{L}_3^{+}\psi^{(3)}_{n}&=(H_{3}-\epsilon_0)(H_{3}-\epsilon_1)(H_{3}-\epsilon_2)\psi^{(3)}_{n}\nonumber\\&=(\mathcal{E}^{(3)}_{n}-\mathcal{E}^{(0)}_{0})(\mathcal{E}^{(3)}_{n}-\mathcal{E}^{(0)}_{1})(\mathcal{E}^{(3)}_{n}-\mathcal{E}^{(0)}_{2})\psi^{(3)}_{n}.\label{L3-L3+}
\end{align}
Concerning the eigenfunctions of the trilayer graphene Hamiltonian (see Eq.(\ref{Psi})), they are expressed in terms of the eigenfunctions of the intertwined auxiliary Hamiltonians $H_{0}$ and $H_{3}$. In fact, for the ground state we will get 
\begin{equation}
\Psi_{0,j}(x,y)=e^{iky}\left(\begin{matrix}
0\\
\psi^{(0)}_{j}
\end{matrix}\right),\quad E_{0}=0,\quad j=0,1,2,\label{base}
\end{equation}
where the index $j$ accounts for the triple degeneracy of $E_{0}$. For the excited states we will have:
\begin{equation}
\Psi_{n-2}(x,y)=\frac{e^{ky}}{\sqrt{2}}\left(\begin{matrix}
i\psi^{(3)}_{n-3}(x)\\
\psi^{(0)}_{n}(x)
\end{matrix}\right),\quad n=3,4,...\label{estados}
\end{equation}
with the corresponding eigenvalues being given by
\begin{equation}
E_{n-2}=\pm\frac{\hbar^{3}\nu^{3}_{0}}{\gamma^{2}_{1}}\sqrt{(\mathcal{E}^{(0)}_{n}-\mathcal{E}^{(0)}_{0})(\mathcal{E}^{(0)}_{n}-\mathcal{E}^{(0)}_{1})(\mathcal{E}^{(0)}_{n}-\mathcal{E}^{(0)}_{2})},\quad\quad n=3,4,\dots.\label{eigenvalores}
\end{equation}
Note that the positive eigenvalues correspond to electrons while the negative ones to holes. One of the key physical quantities is the probability density, defined as $\rho =\Psi^{\dag}\Psi$. If the system is in one of the eigenstates of the $ABC$-trilayer graphene effective Hamiltonian, this quantity becomes:
\begin{align}
\rho_{0,j}(x)&=|\psi^{(0)}_{j}(x)|^{2},\quad j=0,1,2\nonumber\\\rho_{n+1}(x)&=\frac{1}{2}\{|\psi^{(3)}_{n}(x)|^{2}+|\psi^{(0)}_{n+3}(x)|^{2}\},\quad n=0,1,2,...
\end{align}
The corresponding current density is calculated through a standard procedure \cite{Schif}, leading to the following expressions for the $x$ and $y$ current components:
\begin{align}
\begin{aligned}
J_{x,n+1}(x)&= \frac{\hbar^{2}\nu_{0}^{3}}{3\gamma_{1}^{2}}\text{Im}\Bigg[\alpha^{2}(x){\psi_{n+3}^{(0)}}^{*}\psi_{n}^{(3)} +3\alpha(x)W\left(\psi^{(0)}_{n+3},{\psi_{n}^{(3)}}^{*}\right)\\&+\frac{9}{2}\left( \left({{\psi_{n+3}^{(0)}}^{*}}\right)^{''}\psi_{n}^{(3)}+ {\psi_{n+3}^{(0)}}^{*}\left(\psi_{n}^{(3)}\right)''\right)\Bigg],\label{Jx}
\end{aligned}
\end{align}
\begin{equation}
\begin{aligned}
J_{y,n+1}(x)&= \frac{\hbar^{2}\nu_{0}^{3}}{3\gamma_{1}^{2}}\text{Re}\Bigg[\alpha^{2}(x){\psi_{n+3}^{(0)}}^{*}\psi_{n}^{(3)}-3\alpha(x)W\left(\psi^{(0)}_{n+3},{\psi_{n}^{(3)}}^{*}\right)\\&+\frac{9}{2}\left(\left({\psi_{n+3}^{(0)}}\right)^{''}{\psi_{n}^{(3)}}^{*}+ {\psi_{n+3}^{(0)}}^{*}\left(\psi_{n}^{(3)}\right)''\right)\Bigg],\label{Jy}
\end{aligned}
\end{equation}
where $n=0,1,2\dots$. Let us notice that for the three orthogonal eigenstates associated with the ground state energy it turns out that:
\begin{equation}
 J_{x,0} = J_{y,0} = 0.
\end{equation} 
Moreover, if $\psi^{(0)}_{n}$ and  $\psi^{(3)}_{n}$ are real, Eqs.(\ref{Jx}-\ref{Jy}) simplify to $J_{x,n+1}(x)=0$ and 
\begin{equation}
\begin{aligned}
J_{y,n+1}(x)&= \frac{\hbar^{2}\nu_{0}^{3}}{3\gamma_{1}^{2}}\text{Re}\Bigg[\alpha^{2}(x)\psi_{n+3}^{(0)}\psi_{n}^{(3)}-3\alpha(x)W\left(\psi^{(0)}_{n+3},\psi_{n}^{(3)}\right)\\&+\frac{9}{2}\left(\left({\psi_{n+3}^{(0)}}\right)^{''}\psi_{n}^{(3)}+ \psi_{n+3}^{(0)}\left(\psi_{n}^{(3)}\right)''\right)\Bigg].\label{RJy}
\end{aligned}
\end{equation}
Let us stress that the auxiliary potentials $V_{0}(x)$ and $V_{3}(x)$ are just mathematical tools to find exact analytic solutions to the eigenvalue problem for the trilayer graphene effective Hamiltonian. However, the magnetic fields we are dealing with are externally applied to the graphene layers, giving place to phenomena similar to those appearing when the graphene is deformed by strain, or when it is immersed in crossed electric and magnetic fields. Although these processes and the graphene problem we are dealing with represent phenomena of physically different nature, mathematically speaking they are quite similar \cite{Casti,Oliva,Naumis}.

\section{Solvable cases}

In this section, special magnetic fields leading to shape-invariant auxiliary SUSY partner potentials will be considered, which yield exact analytic solutions for the graphene problem \cite{Infeld,Cooper}. The general common properties, as well as the main differences between these magnetic profiles, will be discussed in detail. 
Throughout this work, the parameters $\omega$, $a$ and $D$ of the expressions appearing below will be supposed to be positive \cite{Kuru}.

\subsection{Case I: Constant homogeneous magnetic field}

For the vector potential $\vec{A}=(0,x B_{0},0)$ a constant homologous magnetic field $\vec{B}=(0,0,B_{0})$ perpendicular to the graphene layers is obtained, pointing out along the positive $z$-direction. Thus, $ \displaystyle\alpha(x)= 3k+\frac{3\omega}{2} x$, where $ \displaystyle\omega=\frac{2eB_{0}}{c\hbar}$. If the factorization energies are chosen as $\epsilon _2=0$, $\epsilon _1=\omega$ and $\epsilon _0=2\omega$, the third-order SUSY partner potentials are given by  
\begin{equation}
V_{0}(x)=\frac{\omega^{2}}{4}\left(x+\frac{2k}{\omega}\right)^{2}-\frac{\omega}{2},\quad\quad V_{3}(x)=\frac{\omega^{2}}{4}\left(x+\frac{2k}{\omega}\right)^{2}+\frac{5\omega}{2}.
\end{equation}
As it can be seen, $V_{0}(x)$ and $V_{3}(x)$ correspond to shifted harmonic oscillator potentials. The eigenvalues $\mathcal{E}^{(0)}_{n}$ and  $\mathcal{E}^{(3)}_{n}$ of the corresponding Hamiltonians $H_{0}$ and $H_{3}$ fulfill
\begin{equation}
\mathcal{E}^{(0)}_{0}=0,\quad\mathcal{E}^{(0)}_{1}=\omega,\quad\mathcal{E}^{(0)}_{2}=2\omega,\quad\mathcal{E}^{(0)}_{n}=\mathcal{E}^{(3)}_{n-3}=n\omega,\quad\quad n=3,4,5,...
\end{equation}
The associated eigenfunctions are given by 
\begin{equation}
\psi^{(0)}_{n}(\zeta)=\psi^{(3)}_{n}(\zeta)=C_{n} \exp \left(-\frac{\zeta ^2}{2}\right) H_n(\zeta ),\quad\quad n=0,1,2,...
\end{equation}
where $C_{n}$ is a normalization constant, $H_n(\zeta )$  are the Hermite polynomials and $\zeta=\sqrt{\frac{\omega }{2}} \left(\frac{2 k}{\omega }+x\right)$. 

\begin{figure}[H]
    \centering 
    \includegraphics[width=0.50\textwidth]{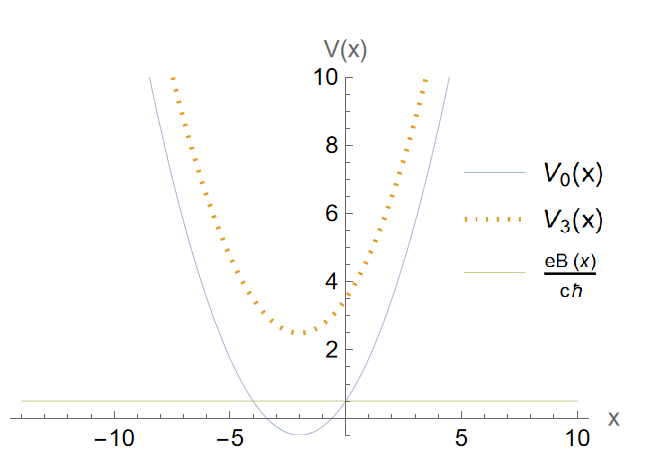}
    \caption{ Plot of the auxiliary potentials $V_0(x)$, $V_3(x)$ and the corresponding constant magnetic field as functions of $x$ for $\omega=k=1$.}
    \label{fig:potentialsI}
\end{figure}

\begin{figure}[ht]
\centering
\begin{subfigure}{0.45\textwidth}
\centering
\includegraphics[width=\linewidth]{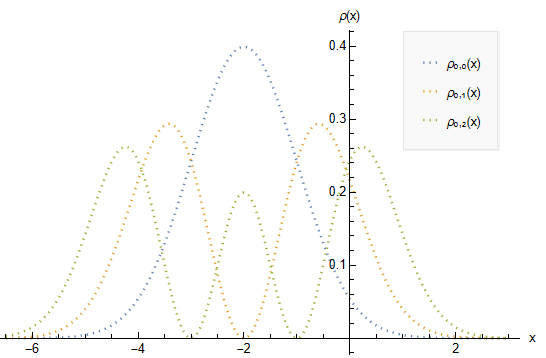}
\caption{Probability densities for the threefold degenerate ground state energy.}
\label{fig:groundI}
\end{subfigure}
\hfill
\begin{subfigure}{0.48\textwidth}
\centering
\includegraphics[width=\linewidth]{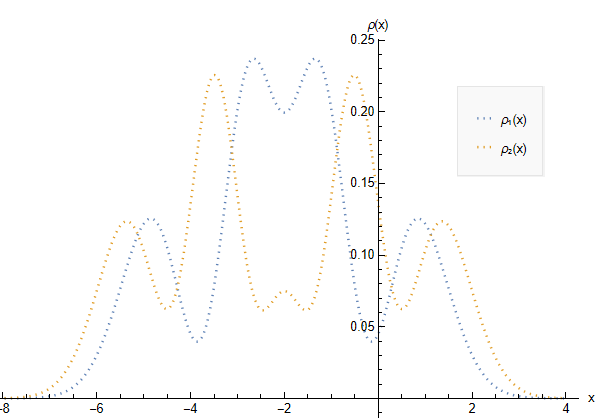}
\caption{Probability densities for the first and second excited states.}
\label{fig:First-secondI}
\end{subfigure}
\caption{Probability densities for some energy eigenstates with $\omega=k=1$.}
\label{fig:statesI}
\end{figure}

\begin{figure}[H]
    \centering
    \includegraphics[width=0.6\textwidth]{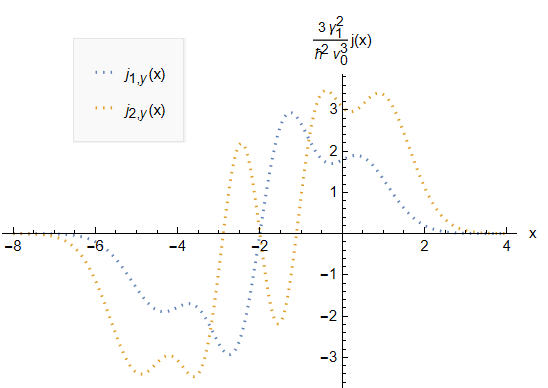}
    \caption{Current density distribution $J_{n+1,y}(x)$ for some energy eigenstates with $\omega=k=1$.}
    \label{fig:CurrentI}
\end{figure}

Going back to our original problem, the eigenvalues $E_n$ for the electrons in trilayer graphene are given by
\begin{equation}
E_{n-2}=\pm\frac{\hbar^{3}\nu_{0}^{3}\omega^{3/2}}{\gamma^{2}_{1}}\sqrt{n(n-1)(n-2)},\quad\quad n=3,4,5,...
\end{equation}
Such energy spectrum does not depend on the wavenumber $k$, although the corresponding eigenfunctions and auxiliary potentials $V_{0}(x)$ and $V_{3}(x)$ do. Such potentials are shown in Figure~\ref{fig:potentialsI}, together with the magnetic field leading to them. Meanwhile, Figure~\ref{fig:groundI} presents the probability densities for the threefold degenerate ground state, while Figure~\ref{fig:First-secondI} shows the probability densities for the first and second excited states. The corresponding current density distributions are shown in Figure~\ref{fig:CurrentI}.  
\subsection{Case II: Hyperbolic well}
The magnetic field of this section has the following hyperbolic form
\begin{equation}
\vec{B}(x)=(0,0,B_{0}\text{sech}^{2}(ax)),
\end{equation}
which is obtained from the vector potential
\begin{equation}
\vec{A}(x)=\left(0,\frac{B_{0}}{a}\text{tanh}(ax),0\right).
\end{equation}
From equation (\ref{Alfa-E}), the function $\alpha(x)$ is now given by 
\begin{equation}
\alpha(x)=3k+3(D-a)\text{tanh}(ax),
\end{equation}
where the parameter $D=\frac{eB_{0}}{a c\hbar}+a$ has dimensions of (length)$^{-1}$. To obtain exactly solvable shape-invariant SUSY partner potentials, the three factorization energies must be taken as $\epsilon_{2}=0$, $\epsilon_{1}=D^{2}+\kappa^{2}-(D-a)^{2}-\left(\frac{\kappa D}{D-a}\right)^{2}$, and $\epsilon_{0}=D^{2}+\kappa^{2}-(D-2a)^{2}-\left(\frac{\kappa D}{D-2a}\right)^{2}$, where $\kappa$ is given by
\begin{equation}
\kappa=3k\frac{(D-2 a) (D-a)}{\left(3 D^2-6aD+2a^{2}\right)}.
\end{equation}
Thus, both the initial auxiliary potential $V_{0}(x)$ and its third-order SUSY partner $V_{3}(x)$ belong to the Rosen-Morse II potentials
\begin{align}
\begin{aligned}
V_0(x)&=D^{2}+\kappa^{2}- D (D+a) \text{sech}^2(a x)+2\kappa D \tanh (a x),\\
V_{3}(x)&=D^{2}+\kappa^{2}-(D-3a)(D-2a)\text{sech}^2(a x)+2\kappa D \tanh (a x).
\end{aligned}
\end{align}
The eigenvalues of the Hamiltonians $H_{0}$ and $H_{3}$ are given by\\

$\mathcal{E}^{(0)}_{0}=0$, $\mathcal{E}^{(0)}_{1}=D^{2}+\kappa^{2}-(D-a)^{2}-\left(\frac{\kappa D}{D-a}\right)^{2}$, $\mathcal{E}^{(0)}_{2}=D^{2}+\kappa^{2}-(D-2a)^{2}-\left(\frac{\kappa D}{D-2a}\right)^{2}$,
\begin{equation}
\mathcal{E}^{(0)}_{n}=\mathcal{E}^{(3)}_{n-3}=D^{2}+\kappa^{2}-(D-an)^{2}-\left(\frac{\kappa D}{D-an}\right)^{2}\quad n=3,4,... N,
\end{equation}
where $|\kappa|<D$ and $Na<D$. Moreover, in terms of $\zeta=\tanh(ax)$, the corresponding eigenfunctions are: 
\begin{equation}
\psi^{(j)}_{n}(\zeta)=C_{n}(1-\zeta)^{\frac{\alpha_{j}}{2}} (\zeta+1)^{\frac{\beta_{j}}{2}} P_n^{(\alpha_{j},\beta_{j})}(\zeta),\quad j=0,3, \quad n=0,1,2,...,N,\label{R-MII}
\end{equation}
with $P_n^{(\alpha_{j},\beta_{j})}$ being the Jacobi polynomials, $C_{n}$ is a normalization constant, and 
\begin{align}
\begin{aligned}
\quad &\quad \quad \quad\quad \alpha_{0}=\frac{\kappa D}{a(D-n a)}+\frac{D}{a}-n,\quad\beta_{0}=-\frac{\kappa D}{ a(D-na)}+\frac{D}{a}-n,\\
\alpha_{3}&=\frac{\kappa D}{a(D-(n+3)a)}+\frac{D}{a}-3-n,\quad\beta_{3}=-\frac{\kappa D}{a(D-(n+3)a)}+\frac{D}{a}-3-n.
\end{aligned}
\end{align}
Let us note that for the eigenfunctions (\ref{R-MII}) to be square-integrable, the parameters $\alpha_{j}$ and $\beta_{j}$ must be strictly positive.

\begin{figure}[H]
    \centering
    \begin{minipage}[b]{0.5\textwidth}
        \centering
        \includegraphics[width=\textwidth]{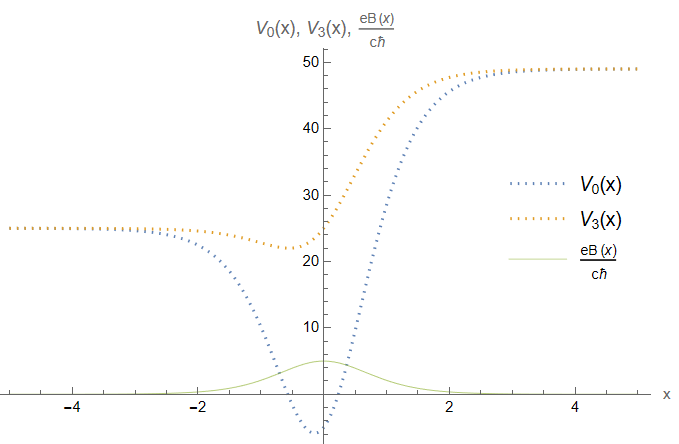}
        \caption{Plot of the auxiliary potentials $V_0(x)$, $V_3(x)$ and the corresponding magnetic field as functions of $x$ for $D=6$, $a=1$, $k=37/30$.}
        \label{fig:potentialsII}
    \end{minipage}
    \hfill
    \begin{minipage}[b]{0.48\textwidth}
        \centering
        \includegraphics[width=\textwidth]{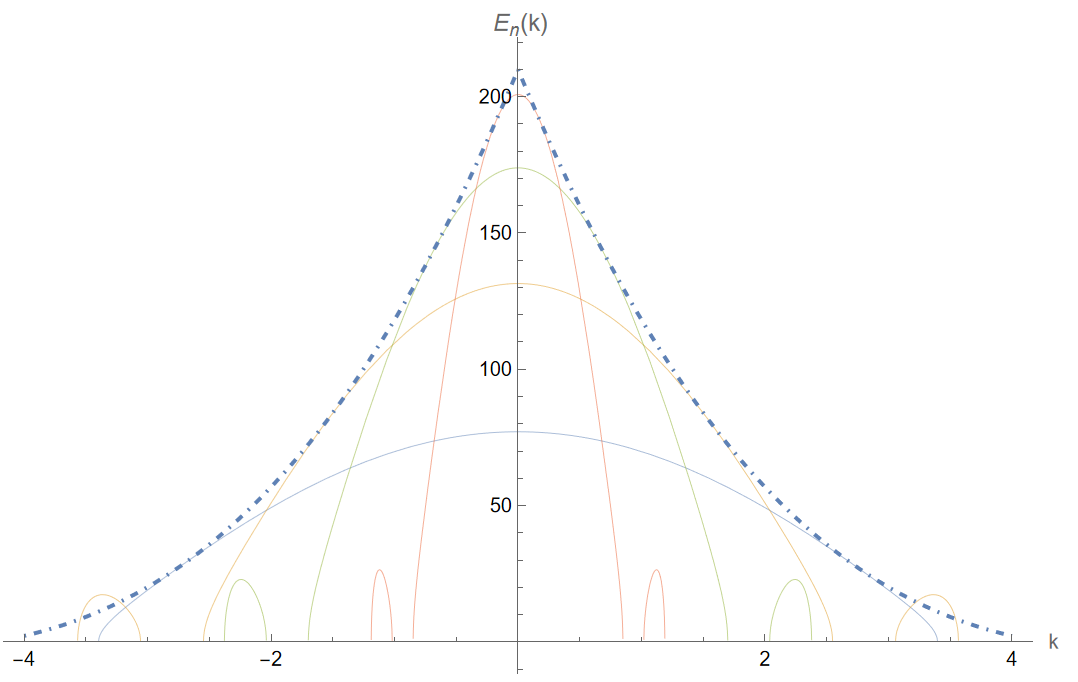}
        \caption{Plot of the eigenvalues $E_n(k)$ as functions of $k$ for $D=7$, $a=1$.}
        \label{fig:E1(k)}
    \end{minipage}
\end{figure}

\begin{figure}[ht]
\centering
\begin{subfigure}{0.48\textwidth}
\centering
\includegraphics[width=\linewidth]{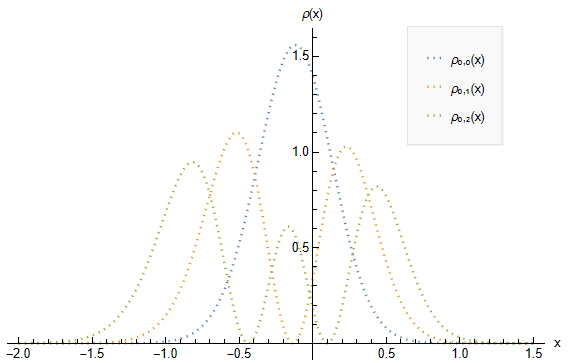}
\caption{Probability densities for the threefold degenerate ground state energy.}
\label{fig:groundII}
\end{subfigure}
\hfill
\begin{subfigure}{0.5\textwidth}
\centering
\includegraphics[width=\linewidth]{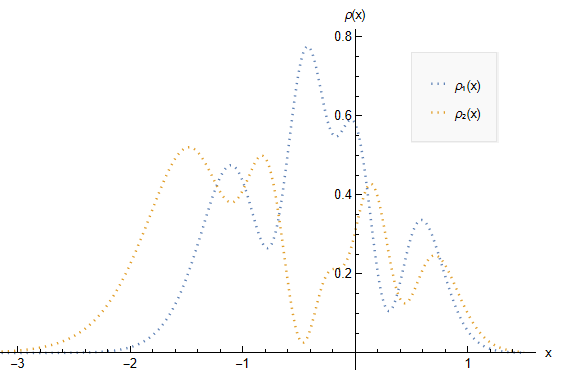}
\caption{Probability densities for the first and second excited states.}
\label{fig:First-secondII}
\end{subfigure}
\caption{Probability densities for some energy eigenstates with $D=8$, $a=1$, $k=73/67$.}
\label{fig::DensitiesII}
\end{figure}

\begin{figure}[H]
    \centering 
    \includegraphics[width=0.6\textwidth]{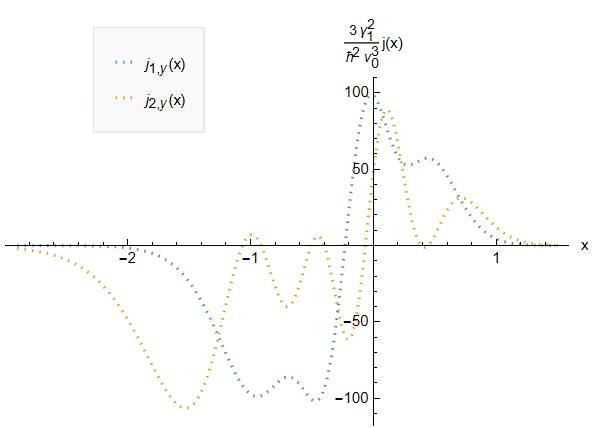}
    \caption{Current density distribution $J_{n+1,y}(x)$ for some energy eigenstates with $D=8$, $a=1$, $k=11/10$.}
    \label{fig:CurrentII}
\end{figure}

Taking into account these results, the eigenvalues of the $ABC$-stacked trilayer graphene effective Hamiltonian in the magnetic field $\vec{B}(x)=(0,0,B_{0} \text{sech}^{2}(ax))$ are given by
\begin{equation}
E_{n-2}=\frac{\hbar^{3}\nu^{3}_{0}(\mathcal{E}^{(0)}_{n})^{3/2}}{\gamma^{2}_{1}}\sqrt{(1-\omega_{n})(1-\delta_{n})},\quad\quad n=2,3,4,...,N,\label{E2}
\end{equation}
where
\begin{equation}
\begin{aligned}
\omega_{n}=\frac{D^{2}+\kappa^{2}-(D-a)^{2}-\left(\frac{\kappa D}{D-a}\right)^{2}}{D^{2}+\kappa^{2}-(D-an)^{2}-\left(\frac{\kappa D}{D-an}\right)^{2}},\quad\quad
\delta_{n}=\frac{D^{2}+\kappa^{2}-(D-2a)^{2}-\left(\frac{\kappa D}{D-2a}\right)^{2}}{D^{2}+\kappa^{2}-(D-an)^{2}-\left(\frac{\kappa D}{D-an}\right)^{2}}.
\end{aligned}
\end{equation}
Figure~\ref{fig:potentialsII} illustrates the auxiliary potentials $V_{0}(x)$, $V_{3}(x)$, and the corresponding magnetic field. The eigenvalues $E_{n}(k)$ as functions of $k$ are shown in Figure~\ref{fig:E1(k)}; meanwhile, Figures~\ref{fig:groundII} and \ref{fig:First-secondII} show the probability density for the threefold degenerate ground state energy, and for the first and second excited states, respectively. Finally, Figure~\ref{fig:CurrentII} illustrates the non-null current density distributions for some energy eigenstates.
As can be seen in Figure~\ref{fig:E1(k)}, the eigenvalues (\ref{E2}) depend on the wavenumber $k$. Moreover, a finite discrete spectrum which is bounded in the $k-E$ plane is obtained, with the envelope of the family of curves $E_{n}(k)$ been as well drawn. Such envelope is defined by the curve $\mathcal{E}(k) =bk^{3}+ck^{2}+dk+e$, where the constants $b$, $c$, $d$, $e$ depend on the parameters $D$ and $a$. The first derivative of this third degree polynomial is proportional to the group velocity in $y$-direction, while the second derivative is related to the $[M_{inert}]^{2,2}$ component of the effective mass tensor, namely,
\begin{equation}
[M_{inert}]^{2,2}=\frac{\hbar}{6bk}, \quad\quad v_{g}=\frac{\hbar^{2}\nu^{3}}{\gamma_{1}^{2}}(3bk^{2}+2ck+d),
\end{equation}
where   
\begin{equation*}
b=\mp\frac{27 D^2 (a-D)^2 (D-2 a)^2}{\left(2 a^2-6 a D+3 D^2\right)^3},\quad\quad c=\frac{9D (a-D) (2 a-D) \left(5 a^2-6 a D+3 D^2\right)}{\left(2 a^2-6 a D+3 D^2\right)^2},
\end{equation*}
\begin{equation}
d=\mp\frac{3 \left(4 a^4-12 a^3 D+18 a^2 D^2-12 a D^3+3 D^4\right)}{2 a^2-6 a D+3 D^2},\quad\quad e=(a - D) (2 a - D) D.
\end{equation}
\subsection{Case III: Trigonometric singular well}
Let us consider a trigonometric magnetic field, of the form  
\begin{equation}
\vec{B}(x)=(0,0,B_{0}\csc^{2}(ax))\quad 0\leq ax\leq\pi,
\end{equation}
which is obtained from the vector potential $\vec{A}(x)=(0,-\frac{B_{0}}{a}\cot(ax),0)$. Therefore, the function $\alpha(x)$ is given by 
\begin{equation}
\alpha(x)=3k-3(D+a)\cot(ax),
\end{equation}
where $D=\frac{eB_{0}}{ac\hbar}+a$ is a constant with dimensions of (length)$^{-1}$. In order to arrive to the auxiliary shape-invariant SUSY partner potentials, the factorization energies must be taken as $\epsilon_{2}=0$, $\epsilon_{1}=\kappa^{2}-D^{2}+(D+a)^{2}-\left(\frac{\kappa D}{D+a}\right)^{2}$, and $\epsilon_{0}=\kappa^{2}-D^{2}+(D+2a)^{2}-\left(\frac{\kappa D}{D+2a}\right)^{2}$, where $\kappa$ is a constant defined as 
\begin{equation}
\kappa=3k\frac{(D+a) (D+2a)}{3 D^2+6Da+2 a^2}.
\end{equation}
The potential $V_{0}(x)$ and its third-order SUSY partner $V_{3}(x)$ belong to the trigonometric Rosen-Morse (TRM) potentials \cite{Gango,Jun},
\begin{align}
\begin{aligned}
V_{0}(x)&=\kappa ^2 - D^2+D (D-a)\csc^2(ax)-2\kappa D\cot (a x),\\
V_3(x)&=\kappa ^2 - D^2+(D+3 a) (D+2 a) \csc ^2(a x)-2\kappa D \cot (a x),
\end{aligned}
\end{align}   
which is consistent with the notation used in \cite{Kuru}. The corresponding energy eigenvalues are given by $\mathcal{E}^{(0)}_{0}=0$, $\mathcal{E}^{(0)}_{1}=\kappa^2 - D^2+(D+a)^{2}-\left(\frac{\kappa D}{D+a}\right)^{2}$, $\mathcal{E}^{(0)}_{2}=\kappa ^2 - D^2+(D+2a)^{2}-\left(\frac{\kappa D}{D+2a}\right)^{2}$, and 
\begin{equation}
\mathcal{E}^{(0)}_{n}=\mathcal{E}^{(3)}_{n-3}=\kappa ^2 - D^2+(D+an)^{2}-\left(\frac{\kappa D}{D+an}\right)^{2},\quad\quad n=3,4,....
\end{equation}
The associated eigenfunctions for both Hamiltonians $H_{0}$ and $H_{3}$ take the form:  
\begin{equation}
\psi^{(j)}_{n}(\zeta)=C_{n}(-1)^{-\frac{\alpha_{j}}{2}} \left(\zeta^{2}+1\right)^{-\frac{\alpha_{j}}{2}} \text{e}^{-\beta_{j} \text{arccot}(\zeta)} P_n^{(\alpha_{j}-i \beta_{j},\alpha_{j}+i \beta_{j})}(i \zeta),\quad j=0,3,\quad n=0,1,2,...
\end{equation}
where $C_{n}$ is a normalization constant, 
\begin{align}
\begin{aligned}
\zeta&=\cot(ax),\quad \alpha_{0}=n+\frac{D}{a},\quad\beta_{0}=\frac{\kappa D}{a(D+an)},\\
&\alpha_{3}= n+\frac{D}{a}+3,\quad\beta_{3}=\frac{\kappa D}{a(D+a(n+3))},
\end{aligned}
\end{align}
and $ P_n^{(\alpha_{j}-i \beta_{j},\alpha_{j}+i \beta_{j})}(i \zeta)$ are the Jacobi polynomials with complex indices and arguments. Due to such a complex nature, they are not typically used for direct application in physical problems. Instead, an alternative representation of the eigenfunctions of the trigonometric Rosen-Morse potential, in terms of real orthogonal polynomials with real arguments could be employed \cite{Comp}.

\begin{figure}[H]
    \centering
    \begin{minipage}[b]{0.5\textwidth}
        \centering
        \includegraphics[width=\textwidth]{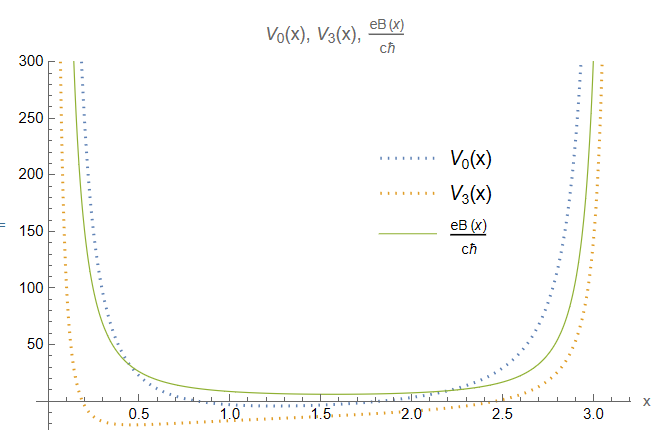}
        \caption{Plot of the auxiliary potentials $V_0(x)$, $V_3(x)$ and the corresponding magnetic field as functions of $x$ for $D=4$, $a=1$, $k=37/45$.}
        \label{fig:potentialsIII}
    \end{minipage}
    \hfill
    \begin{minipage}[b]{0.45\textwidth}
        \centering
        \includegraphics[width=\textwidth]{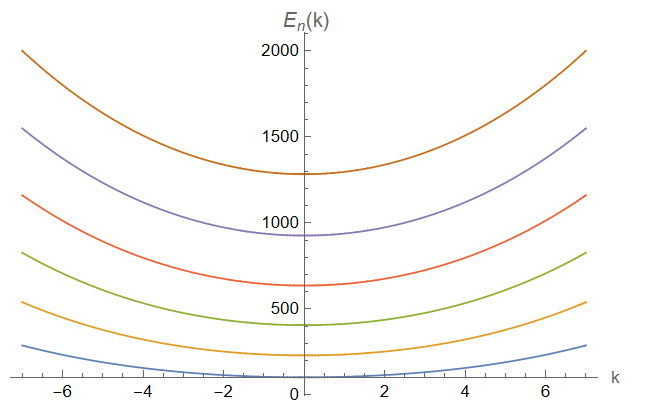}
        \caption{Plot of the eigenvalues $E_n(k)$ as  functions of $k$ for $D=4$, $a=1$.}
        \label{fig:E2(k)}
    \end{minipage}
\end{figure}

\begin{figure}[ht]
\centering
\begin{subfigure}{0.48\textwidth}
\centering
\includegraphics[width=\linewidth]{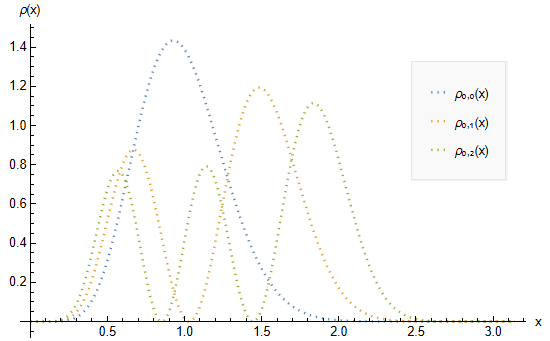}
\caption{Probability densities for the threefold degenerate ground state energy.}
\label{fig:groundIII}
\end{subfigure}
\hfill
\begin{subfigure}{0.48\textwidth}
\centering
\includegraphics[width=\linewidth]{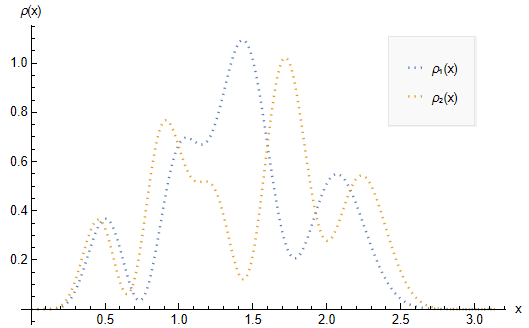}
\caption{Probability densities for the first and second excited states.}
\label{fig:First-secondIII}
\end{subfigure}
\caption{Probability densities for some energy eigenstates with $D=4$, $a=1$, $k=37/15$.}
\label{fig::DensitiesIII}
\end{figure}

\begin{figure}[H]
    \centering 
    \includegraphics[width=0.60\textwidth]{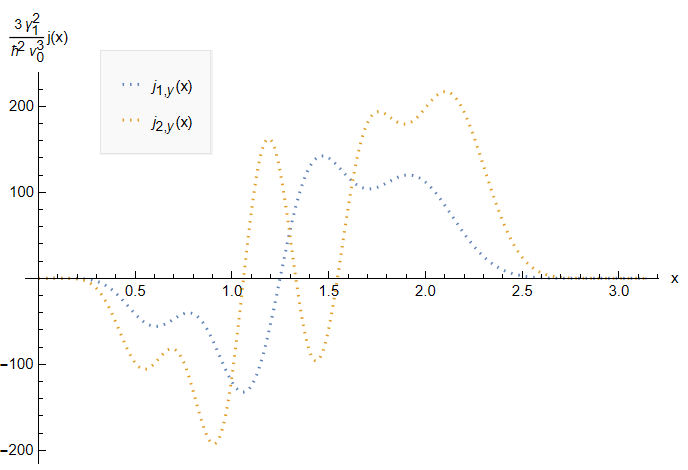}
    \caption{Current density distribution $J_{n+1,y}(x)$ for some energy eigenstates with $D=4$, $a=1$, $k=37/15$.}
    \label{fig:CurrentIII}
\end{figure}

From these results, the eigenvalues of the trilayer graphene effective Hamiltonian $H$ for electrons are given by 
\begin{equation}
E_{n-2}=\frac{\hbar^{3}\nu^{3}_{0}(\mathcal{E}^{(0)}_{n})^{3/2}}{\gamma^{2}_{1}}\sqrt{(1-\omega_{n})(1-\delta_{n})},\quad\quad n=2,3,4,...,\label{E3}
\end{equation}
where
\begin{equation}
\begin{aligned}
\omega_{n}=\frac{\kappa^{2}-D^{2}+(D+a)^{2}-\left(\frac{\kappa D}{D+a}\right)^{2}}{\kappa^{2}-D^{2}+(D+an)^{2}-\left(\frac{\kappa D}{D+an}\right)^{2}},\quad\quad
\delta_{n}=\frac{\kappa^{2}-D^{2}+(D+2a)^{2}-\left(\frac{\kappa D}{D+2a}\right)^{2}}{\kappa^{2}-D^{2}+(D+an)^{2}-\left(\frac{\kappa D}{D+an}\right)^{2}}.
\end{aligned}
\end{equation}
Figure~\ref{fig:potentialsIII} shows the auxiliary potentials $V_{0}(x)$, $V_{3}(x)$, and the corresponding magnetic field. The eigenvalues $E_{n}(k)$ as functions of $k$ are presented in Figure~\ref{fig:E2(k)}. The probability densities for the threefold degenerate ground state, as well as the first and second excited states, are shown in Figures \ref{fig:groundIII} and \ref{fig:First-secondIII}, respectively. The corresponding current density distributions for some energy eigenstates are plotted in Figure~\ref{fig:CurrentIII}.
\subsection{Case IV: Exponentially decaying field}
\begin{figure}[H]
    \centering
    \begin{minipage}[b]{0.48\textwidth}
        \centering
        \includegraphics[width=\textwidth]{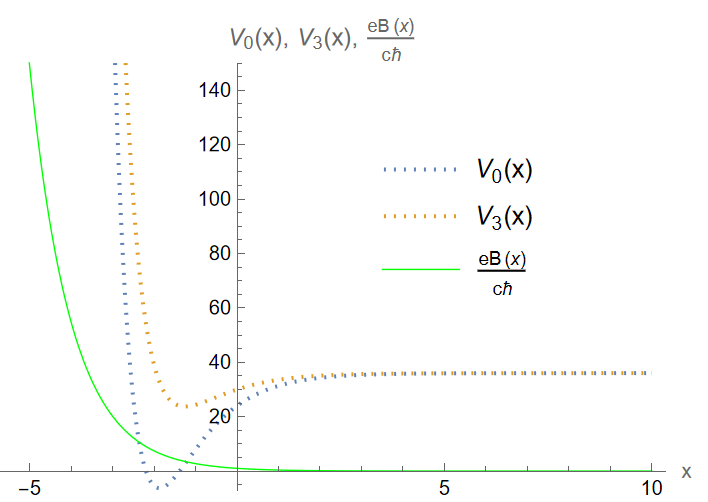}
        \caption{Plot of the auxiliary potentials $V_0(x)$, $V_3(x)$, and the corresponding magnetic field as functions of $x$ for $D=a=1$, $k=5$.}
        \label{fig:potentialsIV}
    \end{minipage}
    \hfill
    \begin{minipage}[b]{0.50\textwidth}
        \centering
        \includegraphics[width=\textwidth]{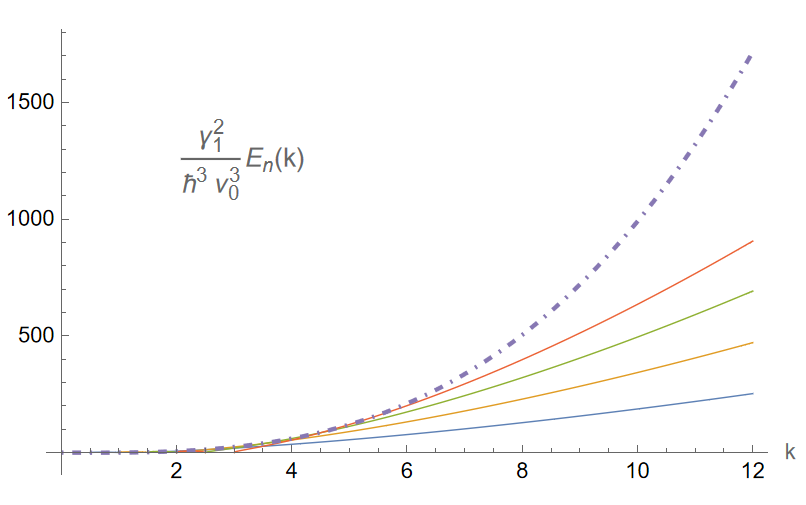}
        \caption{Plot of the energy eigenvalues $E_n(k)$ as functions of $k$ for $a=1$.}
        \label{fig:E3(k)}
    \end{minipage}
\end{figure}

We consider now a magnetic field decaying exponentially in the positive $x$-direction in the way
\begin{equation}
\vec{B}(x)=(0,0,B_{0}\text{e}^{-ax}).
\end{equation} 
Such a magnetic field arises from the vector potential
\begin{equation}
\vec{A}(x)=(0,-\frac{B_{0}}{a}\text{e}^{-ax},0).
\end{equation} 
Thus, $\alpha(x)$ is expressed as: 
\begin{equation}
\alpha(x)=3\kappa-3a-3D\text{e}^{-ax},
\end{equation} 
where  
\begin{equation}
\kappa=k+a,\quad D=\frac{B_{0}e}{\hbar c a}.
\end{equation}
Choosing now the factorization energies as $\epsilon_{2}=0$, $\epsilon_{1}=\kappa^{2}-(\kappa-a)^{2}$, and $\epsilon_{0}=\kappa^{2}-(\kappa-2a)^{2}$, the two third-order shape-invariant SUSY partner potentials become:
\begin{align}
\begin{aligned}
V_0(x)&=\kappa^{2}+D^2 \text{e}^{-2 a x}-2 D \left(\kappa+\frac{a}{2} \right) \text{e}^{-a x},\\
V_3(x)&=\kappa^{2}+D^2 \text{e}^{-2 a x}-2 D \left(\kappa-\frac{5}{2}a \right) \text{e}^{-a x}.
\end{aligned}
\end{align}
They belong to the Morse family of potentials, whose energy eigenvalues are $\mathcal{E}^{(0)}_{0}=0$ , $\mathcal{E}^{(0)}_{1}=\kappa^{2}-(\kappa-a)^{2}$, $\mathcal{E}^{(0)}_{2}=\kappa^{2}-(\kappa-2a)^{2}$,
\begin{equation}
\mathcal{E}^{(0)}_{n}=\mathcal{E}^{(3)}_{n-3}=\kappa^{2}-(\kappa -a n)^2,\quad\quad n=3,4,...\label{Ep2iv}
\end{equation}
The corresponding eigenfunctions are given by: 
\begin{equation}
\psi^{(j)}_{n}(\zeta)=C_{n}\text{e}^{-\frac{\zeta}{2}} \zeta^{\frac{\alpha_{j}}{2}} L_n^{\alpha_{j}}(\zeta),\quad\quad j=0,3,\quad\quad n=0,1,2,...,
\end{equation}
where $C_{n}$ is a normalization constant, $L^{(\alpha)}_{n}(x)$ are the associated Laguerre polynomials, $\zeta=\frac{2D}{a}\text{e}^{-ax}$, and the parameters $\alpha_{0}$, $\alpha_{3}$ are defined by 
\begin{equation}
\alpha_{0}=\frac{2\kappa}{a}-2n,\quad\quad\alpha_{3}=\frac{2\kappa}{a}-2n-6.
\end{equation}
The square-integrability condition requires that $\kappa > na$ for $\psi^{(0)}_{n}(\zeta)$ and $\kappa > (n+3)a$ for $\psi^{(3)}_{n}(\zeta)$. The chosen factorization energies and the eigenvalues of the potential $V_{0}(x)$ lead to the eigenvalues of $H$ for the electrons in trilayer graphene, which are given by 
\begin{equation}
E_{n-2}=\frac{\hbar^{3}\nu^{3}_{0}(\mathcal{E}^{(0)}_{n})^{3/2}}{\gamma^{2}_{1}}\sqrt{(1-\omega_{n})(1-\delta_{n})},\quad\quad n=2,3,4,...,\label{E4}
\end{equation}
where
\begin{equation}
\begin{aligned}
\omega_{n}=\frac{\kappa^{2}-(\kappa-a)^{2}}{\kappa^{2}-(\kappa-an)^{2}},\quad\quad
\delta_{n}=\frac{\kappa^{2}-(\kappa-2a)^{2}}{\kappa^{2}-(\kappa-an)^{2}}.
\end{aligned}
\end{equation}
The expression (\ref{Ep2iv}) indicates that such energy spectrum does not depend on the parameter $D$, thus it is independent of the magnetic field strength, although the eigenfunctions are. The potentials $V_{0}(x)$ and $V_{3}(x)$ are shown in Figure~\ref{fig:potentialsIV}, while the energy eigenvalues $E_{n}(k)$ as functions of $k$ are plotted in Figure~\ref{fig:E3(k)}. Note that the envelope of the family of curves $E_{n}(k)$ is a third degree polynomial, $\mathcal{E}(k)= k^3-ak^{2}$, whose coefficients do not depend on $D$.
 
\begin{figure}[ht]
\centering
\begin{subfigure}{0.49\textwidth}
\centering
\includegraphics[width=\linewidth]{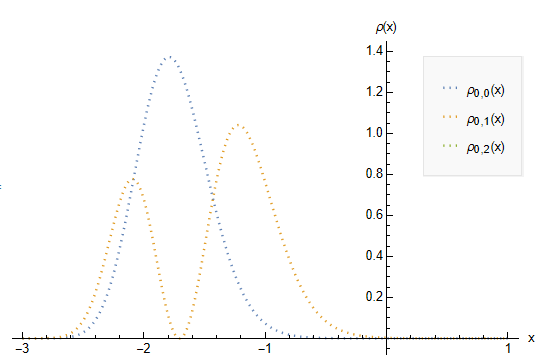}
\caption{Probability densities for the threefold degenerate ground state energy.}
\label{fig:groundIV}
\end{subfigure}
\hfill
\begin{subfigure}{0.49\textwidth}
\centering
\includegraphics[width=\linewidth]{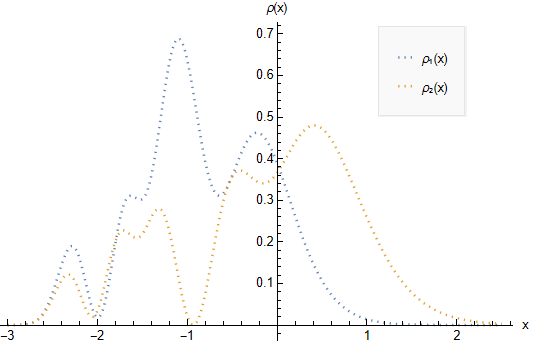}
\caption{Probability densities for the first and second excited states.}
\label{fig:First-secondIV}
\end{subfigure}
\caption{Probability densities for some energy eigenstates with $D = a = 1$, $k = 5$.}
\label{fig::DensitiesIV}
\end{figure}

\begin{figure}[H] 
    \centering 
    \includegraphics[width=0.6\textwidth]{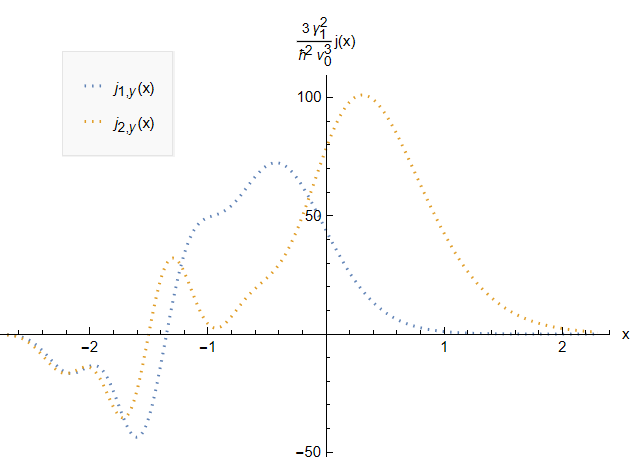}
    \caption{Current density distribution $J_{n+1,y}(x)$ for some energy eigenstates with $D=a=1$, $k=5$.}
    \label{fig:CurrentIV}
\end{figure}

Figures~\ref{fig:groundIV} and \ref{fig:First-secondIV} show the probability densities for the threefold degenerate ground state energy, as well as the first and second excited states, respectively. The corresponding current density distributions for some energy eigenstates are presented in Figure~\ref{fig:CurrentIV}. 

\subsection{Case V: Hyperbolic singular field}
The hyperbolic singular magnetic field is defined as
\begin{equation}
\vec{B}(x)=(0,0,B_{0}\text{csch}^{2}(ax)),
\end{equation}
which is derived from the vector potential 
\begin{equation}
\vec{A}(x)=\left(0,-\frac{B_{0}}{a}\text{coth}(ax),0\right).
\end{equation}
Thus, the function $\alpha(x)$ is expressed as 
\begin{equation}
\alpha(x)=3k-3(D+a)\text{coth}(ax),
\end{equation}
where $D$ is a parameter with dimensions of (length)$^{-1}$ defined by $D=\displaystyle\frac{eB_{0}}{c\hbar a}-a$. By choosing the factorization energies as $\epsilon_{2}=0$, $\epsilon_{1}=D^{2}+\kappa^{2}-(D+a)^{2}-\left(\frac{\kappa D}{D+a}\right)^{2}$, $\epsilon_{0}=D^{2}+\kappa^{2}-(D+2a)^{2}-\left(\frac{\kappa D}{D+2a}\right)^{2}$, the third-order shape-invariant SUSY partner potentials $V_{0}(x)$, $V_{3}(x)$ become
\begin{align}
\begin{aligned}
V_0(x)&=D^{2}+\kappa^{2}+D (D-a) \text{csch}^2(a x)-2\kappa D \coth (a x),\\
V_3(x)&=D^{2}+\kappa^{2}+(D+3a)(D+2a)\text{csch}^2(a x)-2 \kappa D\coth (a x),
\end{aligned}
\end{align}
where the parameter $\kappa$ is defined as 
\begin{equation}
\kappa=3k\frac{(D+a) (D+2a)}{\left(3D^{2}+6aD+2a^{2}\right)}.
\end{equation}
They belong to the Eckart family of potentials, whose energy eigenvalues are given by $\mathcal{E}^{(0)}_{0}=0$, $\quad\mathcal{E}^{(0)}_{1}=D^{2}+\kappa^{2}-(D+a)^{2}-\left(\frac{\kappa D}{D+a}\right)^{2}$, $\quad\mathcal{E}^{(0)}_{2}=D^{2}+\kappa^{2}-(D+2a)^{2}-\left(\frac{\kappa D}{D+2a}\right)^{2}$,
\begin{equation}
\mathcal{E}^{(0)}_{n}=\mathcal{E}^{(3)}_{n-3}=D^{2}+\kappa^{2}-(D+na)^{2}-\left(\frac{\kappa D}{D+an}\right)^{2},\quad n=3,4,....
\end{equation}
The corresponding eigenfunctions are expressed in terms of the Jacobi polynomials\\ $P^{(\alpha,\beta)}_{n}(\zeta)$ as follows:  
\begin{equation}
\psi^{(j)}_{n} (\zeta)=C_{n}(\zeta-1)^{\frac{\alpha_{j}}{2}} (\zeta+1)^{\frac{\beta_{j}}{2}} P_{n}^{(\alpha_{j},\beta_{j})}(\zeta)\quad j=0,3,\quad n=0,1,2,\dots,
\end{equation}
where $C_{n}$ is a normalization constant, $\zeta=\coth(ax)$, and the parameters $\alpha_{j}$, $\beta_{j}$ for $j=0,3$ are defined as 
\begin{equation}
\alpha_{0}=\frac{\kappa D}{a(D+na)}-\frac{D}{a}-n,\quad\beta_{0}=-\frac{\kappa D}{a(D+na)}-\frac{D}{a}-n, 
\end{equation}
\begin{equation}
\alpha_{3}=\frac{\kappa D}{a(D+(n+3)a)}-\frac{D}{a}-n-3,\quad\beta_{3}=-\frac{\kappa D}{a(D+(n+3)a)}-\frac{D}{a}-n-3.
\end{equation}
For the eigenfunctions to be physically acceptable it is required that $\kappa>D>0$. Moreover, the normalization condition imposes that $\alpha_{j}>0$ and $\beta_{j}<0$.

\begin{figure}[H]
    \centering
    \begin{minipage}[b]{0.48\textwidth}
        \centering
        \includegraphics[width=\textwidth]{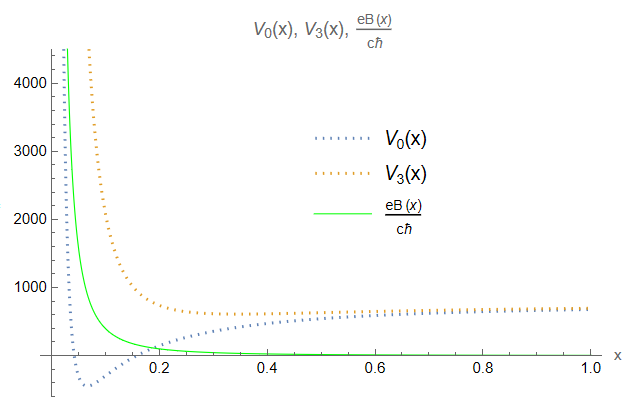}
        \caption{Plot of the auxiliary potentials $V_0(x)$, $V_3(x)$, and the corresponding magnetic field, as functions of $x$ for $D=3$, $a=1$, $k=47/2$.}
        \label{fig:potentialsV}
    \end{minipage}
    \hfill
    \begin{minipage}[b]{0.50\textwidth}
        \centering
        \includegraphics[width=\textwidth]{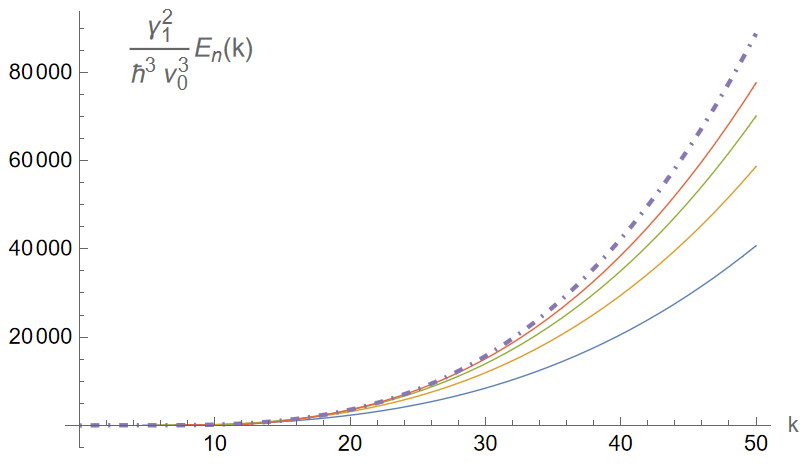}
        \caption{Plot of the eigenvalues $E_n(k)$ as  functions of $k$ for $n=0,1,2$, with $D=3$, $a=1$.}
        \label{fig:E4(k)}
    \end{minipage}
\end{figure}

\begin{figure}[ht]
\centering
\begin{subfigure}{0.49\textwidth}
\centering
\includegraphics[width=\linewidth]{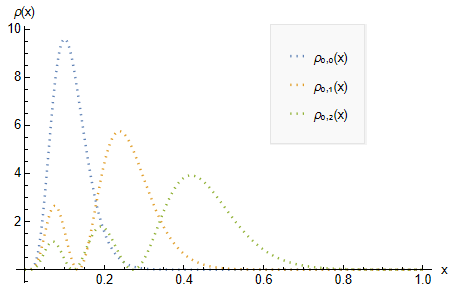}
\caption{Probability densities for the threefold degenerate ground state energy.}
\label{fig:groundV}
\end{subfigure}
\hfill
\begin{subfigure}{0.5\textwidth}
\centering
\includegraphics[width=\linewidth]{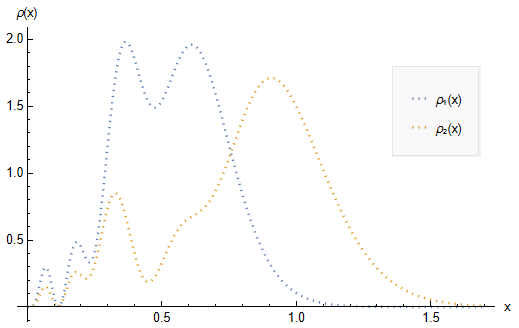}
\caption{Probability densities for the first and second excited states.}
\label{fig:First-secondV}
\end{subfigure}
\caption{Probability densities for some energy eigenstates with $D =3$, $a = 1$, $k = 47/2$.}
\label{fig::DensitiesV}
\end{figure}

\begin{figure}[H]
    \centering 
    \includegraphics[width=0.60\textwidth]{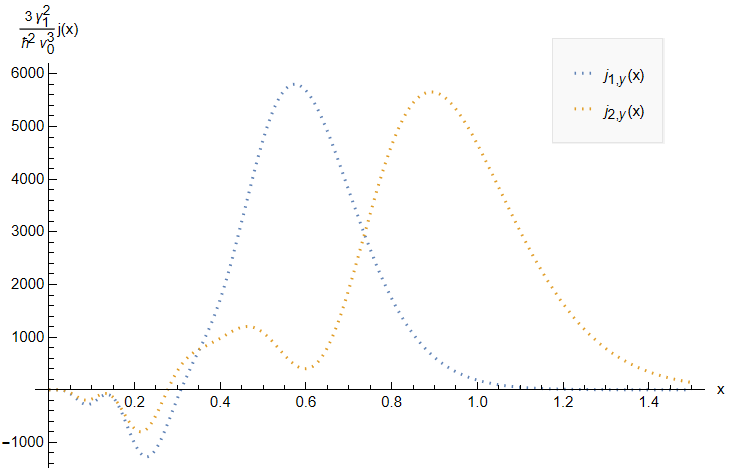}
    \caption{Current density distribution $J_{n+1,y}(x)$ for some energy eigenstates with $D=3$, $a=1$, $k=47/2$.}
    \label{fig:CurrentV}
\end{figure}

The energy eigenvalues for the electrons in trilayer graphene are given now by the following expression 
\begin{equation}
E_{n-2}=\frac{\hbar^{3}\nu^{3}_{0}(\mathcal{E}^{(0)}_{n})^{3/2}}{\gamma^{2}_{1}}\sqrt{(1-\omega_{n})(1-\delta_{n})},\quad\quad n=2,3,4,...,\label{E5}
\end{equation}
where
\begin{equation}
\begin{aligned}
\omega_{n}=\frac{D^{2}+\kappa^{2}-(D+a)^{2}-\left(\frac{\kappa D}{D+a}\right)^{2}}{D^{2}+\kappa^{2}-(D+na)^{2}-\left(\frac{\kappa D}{D+an}\right)^{2}},\quad\quad
\delta_{n}=\frac{D^{2}+\kappa^{2}-(D+2a)^{2}-\left(\frac{\kappa D}{D+2a}\right)^{2}}{D^{2}+\kappa^{2}-(D+na)^{2}-\left(\frac{\kappa D}{D+an}\right)^{2}}.
\end{aligned}
\end{equation}
They represent a family of curves $E(k,n)$ whose envelope is a third-degree polynomial $\mathcal{E}(k)=bk^{3}+ck^{2}+dk +e$, where the polynomial coefficients are given by
\begin{equation*}
b=-\frac{27 D^2 (a+D)^2 (2 a+D)^2}{\left(2 a^2+6 a D+3 D^2\right)^3},\quad c=\frac{9 D (a+D) (2 a+D) \left(5 a^2+6 a D+3 D^2\right)}{\left(2 a^2+6 a D+3 D^2\right)^2},
\end{equation*}
\begin{equation}
d=-\frac{3 \left(4 a^4+12 a^3 D+18 a^2 D^2+12 a D^3+3 D^4\right)}{2 a^2+6 a D+3 D^2},\quad e=D (a + D) (2 a + D).
\end{equation}
Figure~\ref{fig:potentialsV} shows the third-order SUSY partner potentials $V_{0}(x)$, $V_{3}(x)$, and the corresponding magnetic field, while the energy eigenvalues as functions of $k$ are drawn in Figure~\ref{fig:E4(k)}. In addition, the probability densities for the threefold degenerate ground state energy, as well as for the first and the second excited states are shown in Figures~\ref{fig:groundV} and \ref{fig:First-secondV}, respectively. The corresponding probability current distribution is plotted in Figure~\ref{fig:CurrentV}.
\subsection{Case VI: Singular magnetic field}
The last case to be considered is the singular magnetic field, defined by:
\begin{equation}
\vec{B}(x)=\left(0,0,\frac{B_{0}}{x^{2}}\right).
\end{equation} 
This magnetic field is obtained from the vector potential
\begin{equation}
\vec{A}(x)=\left(0,-\frac{B_{0}}{x},0\right).
\end{equation}
Thus, the function $\alpha(x)$ can be expressed as 
\begin{equation}
\alpha(x)=3k-\frac{3(D+1)}{x},
\end{equation}
where $D$ is a parameter with dimensions of (lenght)$^{-1}$ defined by:
\begin{equation}
D=\displaystyle\frac{eB_{0}}{c\hbar }-1.
\end{equation} 
The factorization energies used for generating the third-order SUSY partner potentials are chosen as:
\begin{equation}
\epsilon_{2}=0,\quad\epsilon_{1}=\kappa ^2-\frac{D^2 \kappa^2}{(D+1)^{2}},\quad\epsilon_{0}=\kappa ^2-\frac{D^2 \kappa ^2}{(D+2)^2},
\end{equation}
where $\kappa$ is given by 
\begin{equation}
\kappa =3k\frac{(D+1) (D+2)}{3 D^2+6 D+2}.
\end{equation}
The shape-invariant third-order SUSY partner potentials $V_{0}(x)$, $V_{3}(x)$ belong now to the radial Coulomb family of potentials 
\begin{align}
\begin{aligned}
V_{0}(x)&=\kappa ^2+\frac{(D-1)D }{x^2}-\frac{2 D \kappa }{x},\\
V_{3}(x)&=\kappa ^2+\frac{(D+2)(D+3) }{x^2}-\frac{2 D \kappa }{x},
\end{aligned}
\end{align}
where the terms proportional to $\frac{1}{x^{2}}$ correspond to centrifugal potentials while $-\frac{2 D \kappa}{x}$ characterizes the Coulomb interaction. This energy eigenvalues are given by:
\begin{align}
\begin{aligned}
\mathcal{E}^{(0)}_{0}=0,&\quad\mathcal{E}^{(0)}_{1}=\kappa ^2-\frac{D^2 \kappa^2}{(D+1)^2}, \quad\mathcal{E}^{(0)}_{2}=\kappa ^2-\frac{D^2 \kappa ^2}{(D+2)^2},\\
\mathcal{E}^{(0)}_{n}&=\mathcal{E}^{(3)}_{n-3}=\kappa ^2-\frac{D^2 \kappa ^2}{(D+n)^2},\quad\quad n=3,4,\dots.
\end{aligned}
\end{align}
The corresponding eigenfunctions involve the Laguerre polynomials $L^{a}_{n}(\zeta)$ in the way
\begin{equation}
\psi^{(j)}_{n} (\zeta_{j})=C_{n}\zeta_{j}^{D+j} \text{e}^{-\frac{\zeta_{j}}{2}} L^{\alpha_{j}}_{n}(\zeta_{j}),\quad j=0,3,\quad n=0,1,\dots,
\end{equation}
where $C_{n}$ is an integration constant,
\begin{equation}
\zeta_{0}=\frac{2 D \kappa }{D+n}x,\quad\quad\zeta_{3}=\frac{2 D \kappa }{D+n+3}x,
\end{equation}
and the parameters $\alpha_{0}$, $\alpha_{3}$ are given by 
\begin{equation}
\alpha_{0}=2D-1,\quad\quad\alpha_{3}=2D+5.
\end{equation}
The normalization conditions implies that $D>1$ and $\kappa > 0$. Gluing together  all this information, it turns out that the eigenvalues of $H$ for the charge carries in trilayer graphene become
\begin{equation}
E_{n-2}=\pm\frac{\hbar^{3}\nu^{3}_{0}(\mathcal{E}^{(0)}_{n})^{3/2}}{\gamma^{2}_{1}}\sqrt{(1-\omega_{n})(1-\delta_{n})},\quad\quad n=3,4,...
\end{equation}
where 
\begin{equation}
\omega_{n}=\frac{\kappa^{2}-\frac{D^{2}\kappa^{2}}{(D+1)^{2}}}{\kappa^{2}-\frac{D^{2}\kappa^{2}}{(D+n)^{2}}},\quad\quad\delta_{n}=\frac{\kappa ^2-\frac{D^2 \kappa ^2}{(D+2)^2}}{\kappa^{2}-\frac{D^{2}\kappa^{2}}{(D+n)^{2}}}.
\end{equation}

\begin{figure}[H]
    \centering
    \begin{minipage}[b]{0.48\textwidth}
        \centering
        \includegraphics[width=\textwidth]{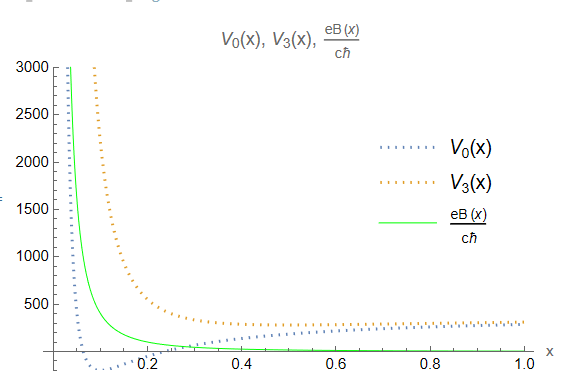}
        \caption{Plot of the potentials $V_0(x)$, $V_3(x)$, and the corresponding magnetic field as functions of $x$ for $D=3$, $k=47/3$.}
        \label{fig:potentialsVI}
    \end{minipage}
    \hfill
    \begin{minipage}[b]{0.50\textwidth}
        \centering
        \includegraphics[width=\textwidth]{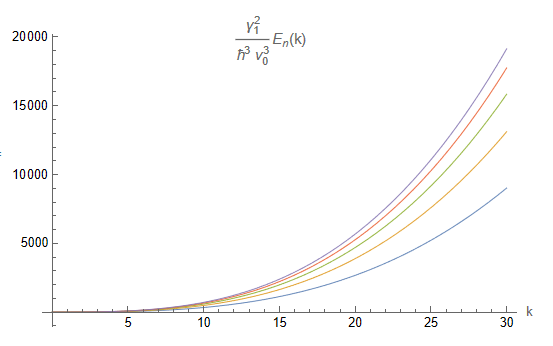}
        \caption{Plot of eigenvalues $E_n(k)$ as functions of $k$ for $n=0,1,2$, with $D=3$.}
        \label{fig:E5(k)}
    \end{minipage}
\end{figure}

As in most previous cases, the energy spectrum depends on the wavenumber $k$. Figure~\ref{fig:potentialsVI} shows the third-order SUSY partner potentials $V_{0}(x)$, $V_{3}(x)$, and the associated magnetic field while the energy eigenvalues as functions of $k$ are plotted in Figure~\ref{fig:E5(k)}. 

\begin{figure}[ht]
\centering
\begin{subfigure}{0.45\textwidth}
\centering
\includegraphics[width=\linewidth]{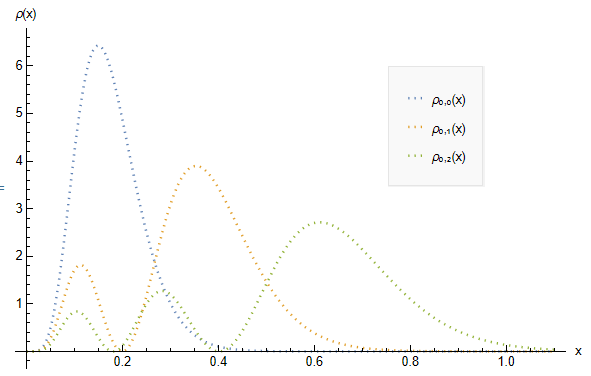}
\caption{Probability densities for the threefold degenerate ground state energy.}
\label{fig:groundVI}
\end{subfigure}
\hfill
\begin{subfigure}{0.53\textwidth}
\centering
\includegraphics[width=\linewidth]{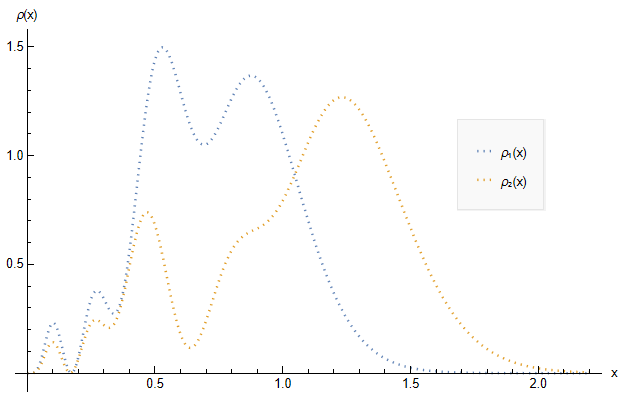}
\caption{Probability densities for the first and second excited states.}
\label{fig:First-secondVI}
\end{subfigure}
\caption{Probability densities for some energy eigenstates with $D =3$, $k = 47/3$.}
\label{fig::DensitiesVI}
\end{figure}

\begin{figure}[H] 
    \centering 
    \includegraphics[width=0.60\textwidth]{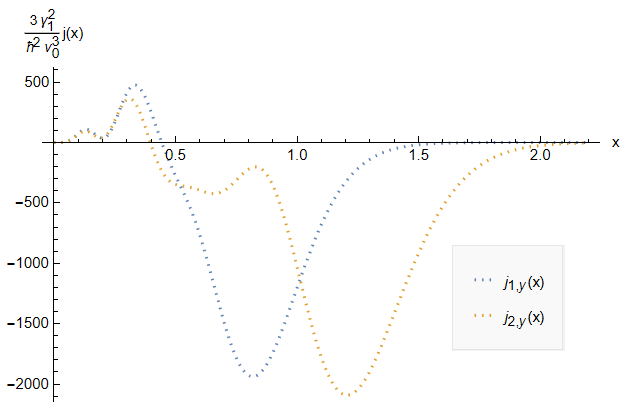}
    \caption{Current density distribution $J_{n+1,y}(x)$ for some energy eigenstates with $D=3$, $k=47/3$.}
    \label{fig:CurrentVI}
\end{figure}

Figures \ref{fig:groundVI} and \ref{fig:First-secondVI} show the probability densities for the threefold degenerate ground state energy, as well as for the first and second excited states, respectively. The corresponding probability current distribution are shown in Figure~\ref{fig:CurrentVI}.

\section{Conclusions}
In this work, the third-order supersyymmetric quantum mechanics was successfully implemented to solve the effective Hamiltonian for the low energy electrons in $ABC-$stacked trilayer graphene placed in external magnetic fields perpendicular to the surface. Exact analytic expressions for the bound states of the effective Hamiltonian were obtained for some special magnetic field profiles. The auxiliary third-order SUSY partner potentials were found to be shape-invariant when the factorization energies are chosen as the ground, the first, and the second energy eigenvalues. It is also seen that for most of the magnetic field profiles the energy eigenvalues depend explicitly on the wavenumber $k$, except for a constant magnetic field where the energy eigenvalues depend only on the principal quantum number $n$. In contrast to what happens for single-layer and bilayer graphene, for trilayer graphene the ground state energy level exhibits a threefold degeneracy. It is important to mention that, depending on the wavenumber $k$, there are cases in which the energy spectrum $E_{n}(k)$ is discrete and finite (Cases II, IV, and V). For these three cases the envelope of the family of curves $E(n,k)$ has been found, which corresponds to a third-degree polynomial that touches the energy eigenvalues at the points where the bound states transform into scattering states. From such an envelope, we have shown that the group velocity in $y$-direction and the only nonzero component of the effective mass tensor for thrilayer graphene are not constant, i.e., there is a dependence on the parameters $D$ and $a$. In fact, in case IV the coefficients of the envelope do not depend on $D$, which is linear in the field amplitude $B_{0}$. However, in cases II and V there is an explicit dependence on the parameters of the field, and therefore the limits $D\rightarrow 0$ and $D \gg 0$ deserve attention. In the limit ($D\rightarrow 0$) it is observed that the group velocity becomes constant, since $e$ is the only coefficient that does not vanish at this limit, which implies that the effective mass tends to infinity. On the other hand, in the limit $D\gg 0$ it is seen that the effective mass and the group velocity are not constant, since there is a dependence on the wave vector $k$. It should be stressed that this analysis is only valid for the chosen Landau gauge, which is defined when the vector potential is taken as $(0, A_{y}(x),0)$. 
\section{Acknowledgments}
This work was supported by the Secretariat of Science, Humanities, Technology and Innovation (SECIHTI, Mexico).
\bibliographystyle{unsrt}
\bibliography{mibiblio}
\end{document}